\documentclass[
reprint,
aps,
prb,
superscriptaddress,
longbibliography
]{revtex4-2}

\usepackage[T1]{fontenc}
\usepackage[utf8]{inputenc}
\usepackage{graphicx}
\usepackage{amsmath}
\usepackage{amssymb}
\usepackage{bm}
\usepackage{dcolumn}
\usepackage{booktabs}
\usepackage{hyperref}

\usepackage[dvipsnames]{xcolor}
\definecolor{dcyan}{RGB}{0,100,100}

\begin{document}

\title{Spectral Hole Burning, Energy Level Structure, and Optical Coherence of Tm$^{3+}$:LiTaO$_3$}

\author{Carter Gall}
\email[Contact author: ]{cartergall@montana.edu}
\author{Jason Scott}
\author{Rufus Cone}
\author{Charles Thiel}
\author{Matt Jaffe}
\affiliation{Department of Physics, Montana State University, Bozeman, Montana 59717, USA}

\date{December 3, 2026}

\begin{abstract}
We report spectral hole burning, energy level structure, and coherence of the 795~nm $^3$H$_6$ $\rightarrow$ $^3$H$_4$ optical transition of thulium-doped lithium tantalate (Tm$^{3+}$:LiTaO$_3$) at cryogenic temperatures. At 2.25~K and zero applied magnetic field, spectral holes decay with time constants of 2~min and 25~min. This long decay is roughly five orders of magnitude longer than for the millisecond holes produced by $^3$F$_4$ bottleneck storage in other Tm$^{3+}$ hosts. For $^{169}$Tm ($I=1/2$), which has no zero-field hyperfine structure, zero-field side holes suggest population storage in superhyperfine levels that arise in this case from the nuclear quadrupole states of neighboring $^{181}$Ta ($I=7/2$) nuclei.  Two-pulse photon echoes at 2.4~K and zero field give $T_{2}=2.31\,\mu\mathrm{s}$ ($\Gamma_{h}\approx 138$~kHz), with a near-exponential decay that shows no evidence of spectral diffusion on the measurement timescale. Temperature-dependent absorption and fluorescence spectra indicate multiple inequivalent Tm$^{3+}$ sites with a structured absorption envelope extending over approximately 1~THz. Finally, the transition is centered on the rubidium D1 line, allowing direct interfacing with Rb atomic systems without frequency conversion.  These results identify Tm$^{3+}$:LiTaO$_3$ as a promising host for magnet-free spectral filters and quantum networking devices on an emerging nonlinear optical waveguide platform. 
\end{abstract}

\maketitle

\section{Introduction}

Rare earth ion (REI) doped crystals are unique due to their exceptionally low decoherence, long-lived excited electronic and spin states\cite{Zhong2015}, and strong tunability under applied electric and magnetic fields. At cryogenic temperatures, they provide some of the most coherent solid-state environments available~\cite{Boettger2006SpectralDiffusion, Thiel2011RareEarth}, enabling technologies such as spectrally multiplexed quantum memories~\cite{Sinclair2014SpectralMultiplexing,Thiel2014YGG,
Chakraborty2025SpectralRepeater}, reversible microwave-optical transducers~\cite{Williamson2014Transducer}, and spatial-spectral holography (SSH)~\cite{Babbitt2007SSH}.

Over the past decade, lithium niobate (LiNbO$_3$) has become a dominant host for integrated REI devices~\cite{Sinclair2017Waveguide,Thiel2012WaveguideMemories,Thiel2011RareEarth,Saglamyurek2011WaveguideMemory,wangErLiNb2022,Dutta2023AFCMemory} due to a mature waveguide fabrication infrastructure, very large inhomogeneous bandwidth of $\sim$300~GHz, exceptionally large transition oscillator strength, and ability to fabricate other nonlinear optical elements on chip. Despite these advantages, LiNbO$_3$ possesses parasitic absorption features that overlap with the desired peak optical transition~\cite{Sun2012TmLiNbO3}, resulting in background absorption and excess instantaneous spectral diffusion (ISD). In addition, LiNbO$_3$ is prone to photorefractive damage, particularly at cryogenic temperatures.

A structurally isomorphous material, lithium tantalate (LiTaO$_3$), maintains the desirable electro-optic and fabrication advantages of LiNbO$_3$ while exhibiting a higher photorefractive damage threshold. Lithium tantalate also has smaller EO bias drift, lower birefringence, and lower RF loss tangent~\cite{Powell2024DCStableModulators}.  In addition, the $^3$H$_6\rightarrow{}^3$H$_4$ transition of Tm$^{3+}$ in LiTaO$_3$ lies at 795~nm, overlapping the Rb D1 line, which could enable direct interfacing with Rb-based quantum systems. Hybrid links between Rb atomic ensembles and rare-earth-doped crystals have so far required quantum frequency conversion~\cite{Maring2017} or matching the crystal to a telecom photon emitted on an excited-state transition of Rb in four-wave mixing~\cite{Chai2026}. Recently, hybrid repeater architectures pairing single Rb atoms with Tm-doped crystal memories at 795~nm have been proposed, with the Rb D1 line shown experimentally to fall on the long-wavelength edge of the Tm$^{3+}$:LiNbO$_3$ absorption~\cite{Gu2025}. For
other hosts, reaching the Rb wavelength requires compositional tuning. The Tm$^{3+}$:YGG line, for example, is centered 0.35~nm from the D1 line~\cite{Thiel2014YGGDecoherence}, and codoping has been proposed to broaden the inhomogeneous line until it overlaps Rb~\cite{Gu2025}, building on demonstrations that Sc$^{3+}$ and Eu$^{3+}$ codoping broaden the Tm$^{3+}$:YAG line without degrading its coherence properties~\cite{Ferrier2018,Zhang2020}. In Tm$^{3+}$:LiTaO$_3$, by contrast, the absorption maximum lies near the Rb D1 without compositional modification, maximizing the available optical depth at the Rb wavelength.

Yet, LiTaO$_3$ remains essentially unstudied in the context of rare earth quantum information science applications. Previous studies of Tm$^{3+}$:LiTaO$_3$ focused primarily on spectroscopic properties for laser development, both in undoped~\cite{Sokolska2000TmLiTaO3,Sokolska1998LaserAssessment} and MgO-codoped~\cite{Zhang2014TmMgLiTaO3,Gong2012TmMgLiTaO3} Tm$^{3+}$:LiTaO$_3$. Those investigations established strong absorption near 795~nm and raised the possibility that Tm$^{3+}$ occupies multiple inequivalent local environments within the LiTaO$_3$ host~\cite{Sokolska2000TmLiTaO3}. However, the energy-level structure, optical coherence properties, and spectral hole burning dynamics relevant to quantum information and spatial-spectral holographic applications remained unknown.

Here we report spectroscopic and coherence measurements of the 795~nm $^3$H$_6$$\rightarrow$ $^3$H$_4$ transition in congruent Tm$^{3+}$:LiTaO$_3$. High-resolution temperature- and polarization-dependent absorption and fluorescence spectroscopy allow analysis of multiple inequivalent Tm$^{3+}$ sites and provide insight into the underlying crystal-field energy level structure. 

Persistent spectral hole burning measurements were performed to evaluate the utility of Tm$^{3+}$:LiTaO$_3$ for spatial-spectral holography and quantum memory applications. Unexpectedly, Tm$^{3+}$:LiTaO$_3$ exhibits persistent spectral hole lifetimes of 25 minutes at zero applied magnetic field. To the best of our knowledge, such long-lived zero-field persistent spectral holes  have not previously been reported in a Tm$^{3+}$-doped material. In other Tm$^{3+}$-doped hosts at zero field, population storage in the $^3$F$_4$ metastable level produces persistent holes lasting only milliseconds. Longer-lived holes, from population storage in the $^{169}$Tm nuclear hyperfine levels, have required an applied magnetic field~\cite{Thiel2010}.  A 25~min lifetime at zero field therefore indicates a different storage mechanism. This behavior is unusual because $^{169}$Tm$^{3+}$ combines a nuclear spin $I = 1/2$, which has no quadrupole moment, with a non-Kramers singlet ground state, leaving no zero-field hyperfine splitting. In contrast, the $I > 1/2$ nuclei of Eu$^{3+}$ and Pr$^{3+}$ give rise to zero-field hyperfine splittings that provide long-lived shelving states for persistent spectral hole burning~\cite{Lauritzen2012EuHyperfine,Nilsson2004PrHyperfine}, and in Kramers ions such as $^{171}$Yb$^{3+}$ and $^{167}$Er$^{3+}$ coupling between the nucleus and an unpaired electron spin produces zero-field hyperfine structure~\cite{Ortu2018,Kindem2018,Chen2016}.

Finally, two-pulse photon echo measurements were used to investigate optical decoherence on the 795 nm transition. The measured optical coherence lifetimes are a similar order of magnitude to those reported for congruent Tm$^{3+}$:LiNbO$_3$, while the observation of persistent spectral hole burning at zero magnetic field provides a potentially significant advantage for spectral tailoring in quantum information applications. These results all identify Tm$^{3+}$:LiTaO$_3$ as a promising platform for rare-earth quantum information science.

\section{Experimental Methods}

Single-crystal 0.1\% Tm$^{3+}$:LiTaO$_3$ samples of congruent composition were grown by Scientific Materials Corporation (Bozeman, MT), now Teledyne FLIR, using a Czochralski crystal growth method. The crystal was oriented and cut with surfaces perpendicular to the $c$ axis and the $a$ axes.

All measurements were performed in closed-cycle cryostats (Montana Instruments and S2 Corporation) operating at temperatures between 2.25 K and 295 K. A narrow-linewidth tunable diode laser (Toptica DL100) operating near 795~nm was used for spectral hole burning and photon-echo measurements. Fluorescence excitation was performed using a Thorlabs broadband LED source centered around 470~nm. Fluorescence and absorption analysis was performed using a SPEX 14018 spectrometer with PMT detector. Photon echo and spectral hole burning (SHB) measurements were gated using crystal tech AOM and for the persistent spectral hole measurements a mechanical shutter to fully prevent pump leakage was also employed. Pulse timing for echo and SHB measurements was controlled using Stanford Research Systems DG645 Delay generator. Wavelength calibration in vacuum wavelength was measured with a Burleigh (WA-1500) wavemeter. Spectral hole readout was scanned via current modulation of the Toptica DL100 laser by a Stanford Research Systems DS345 function generator. Spectral hole width was interpolated using a $\sim$49.8 MHz free spectral range fiber Fabry-Perot reference. 

\section{Results and Discussion}

\subsection{Energy Level Structure and $^3$H$_6\rightarrow{}^3$H$_4$ Spectra}

\begin{figure}[t]
\centering
\includegraphics[width=\columnwidth]{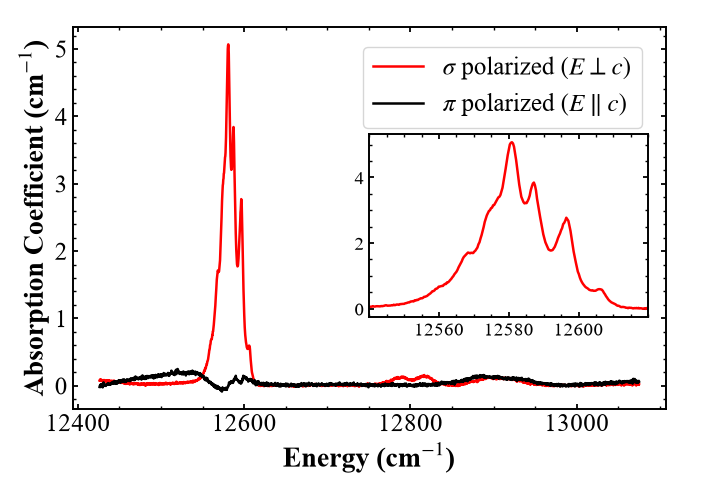}
\caption{ Polarized white-light absorption of the $^3$H$_6\rightarrow{}^3$H$_4$ transition in 0.1\% Tm$^{3+}$:LiTaO$_3$ at 3.5~K, with light propagating along the crystal $a$ axis. Absorption is strong for $\sigma$ polarization ($E\perp c$, red) and nearly absent for $\pi$ polarization ($E\parallel c$, black). Inset: expanded view of the $\sigma$-polarized band, showing several partially overlapping peaks.}
\label{fig:polarization}
\end{figure}

To begin the investigation of the 795 nm $^3$H$_6\rightarrow{}^3$H$_4$ transition in Tm$^{3+}$:LiTaO$_3$, white light absorption measurements were performed at 3.5~K, with light propagating parallel to the crystal $a$-axis, with the electric field polarized parallel or perpendicular to the $c$-axis. As shown in Fig.~\ref{fig:polarization}, strong absorption was observed for $\sigma$ polarization (E $\perp$ c), while only weak absorption is observed for $\pi$ polarization (E $\parallel$ c). The same polarization dependence is seen in other Tm$^{3+}$:LiTaO$_3$~ literature \cite{Sokolska2000TmLiTaO3,Sokolska1998LaserAssessment,Gong2012TmMgLiTaO3} and in Tm$^{3+}$:LiNbO$_3$ \cite{Sun2012TmLiNbO3}.

The strong polarization dependence is consistent with C$_3$ symmetric lithium site occupation by the Tm$^{3+}$ ions. Under C$_3$ symmetry, crystal field levels transform as singlet (A) and doublet (E) irreducible representations, giving rise to the electric dipole selection rules listed in Table~\ref{tab:c3}. Given the strong $\sigma$ polarized (E~$\perp$~$c$) absorption and lack of $\pi$ polarized (E~$\parallel$~$c$) absorption, we infer that one level must be a doublet (E) and the other a singlet (A).

\begin{table}[b]
\caption{Electric-dipole selection rules between singlet (A) and doublet (E) crystal-field levels in C$_3$ symmetry.}
\label{tab:c3}
\begin{ruledtabular}
\begin{tabular}{cccc}
Initial State & Final State & $\sigma$ polarized (E$\perp$$c$)& $\pi$ polarized (E$\parallel$$c$)\\
 A & E & Allowed&Forbidden
\\
E & A & Allowed& Forbidden\\
A& A & Forbidden& Allowed\\
E & E & Allowed & Allowed \\
\end{tabular}
\end{ruledtabular}
\end{table}

\begin{figure}[t]
\centering
\includegraphics[width=\columnwidth]{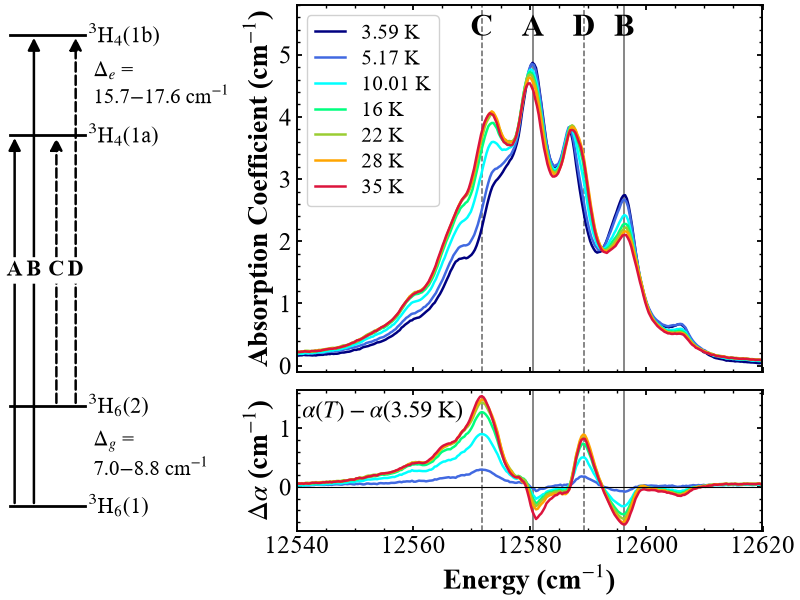}
\caption{Temperature-dependent white-light absorption of Tm$^{3+}$:LiTaO$_3$ from 3.59~K to 35~K. Top: absorption spectra. Bottom: difference spectra $\alpha(T)-\alpha(3.59\,\mathrm{K})$. Solid lines/arrows mark transitions from $^3$H$_6$(1) (A, B), dashed lines/arrows mark thermally activated transitions from $^3$H$_6$(2) (C, D). A and B are peak maxima of the 3.59~K spectrum that lose intensity with increasing temperature, and C and D are the maxima of the 35~K difference spectrum. The splittings are given as ranges because the two independent estimates of each (A$-$C and B$-$D for $^3$H$_6$; B$-$A and D$-$C for $^3$H$_4$) differ by $\sim$2~cm$^{-1}$.} \label{fig:temp_abs} \end{figure}

The polarized absorption spectrum at 795~nm resolves into a complex multi-peaked structure spanning over 1~THz of bandwidth at 3.5~K~(Fig.~\ref{fig:polarization}).
This suggests the absorption profile is composed of contributions from multiple Tm$^{3+}$ sites, each experiencing slightly different crystal field perturbations. 
In the isomorphous host  Tm$^{3+}$:LiNbO$_3$ two singlet (A) $^3$H$_6$ ground state components and a split doublet (E) $^3$H$_4$ excited state were assigned to the corresponding transitions~\cite{Sun2012TmLiNbO3}.  We adopt the same level assignments for Tm$^{3+}$:LiTaO$_3$~(Fig.~\ref{fig:temp_abs}). The overall absorption profile is thus the overlap of multiple inequivalent sites each with four distinct optical transitions from the four crystal field levels.

To identify transitions within the multi-peaked absorption band, spectra recorded between 3.59~K and 35~K were compared~(Fig.~\ref{fig:temp_abs}). At 3.59~K, $k_{B}T = 2.5~\rm{cm}^{-1}$ which is about three times smaller than the $^3$H$_6$(1) -$^3$H$_6$(2) splitting. Thus population is predominantly in the lower level $^3$H$_6$(1), with only a few percent in $^3$H$_6$(2) due to a lack of thermal energy. As temperature increases, thermal excitation promotes population into the higher-lying $^3$H$_6$(2) level, leading to enhanced absorption from transitions originating from $^3$H$_6$(2). The two cold transitions, A and B, were identified as features that both dominate the 3.59~K absorption and lose intensity with increasing temperature, consistent with depopulation of the lowest ground-state level, $^3$H$_6$(1). Because nearly all absorption at 3.59~K originates from $^3$H$_6$(1), the hot transitions contribute negligibly to the spectrum at this temperature and do not shift the observed maxima; we therefore take the positions of A and B as the peak maxima of the 3.59~K spectrum, at 12580.5 and 12596.3~cm$^{-1}$.  To locate the thermally activated (hot) transitions, we subtracted the 3.59~K spectrum from each higher-temperature spectrum (Fig.~\ref{fig:temp_abs}, lower panel). Two features grow with temperature, with maxima at 12571.7~cm$^{-1}$ (C) and 12589.3~cm$^{-1}$ (D). We assign C and D to transitions from the thermally populated $^3$H$_6$(2) level to the same $^3$H$_4$ levels reached by A and B, respectively.

Under this assignment, A$-$C and B$-$D both measure the $^3$H$_6$(1)--$^3$H$_6$(2) splitting $\Delta_g$, while B$-$A and D$-$C both measure the $^3$H$_4$(1a)--$^3$H$_4$(1b) splitting $\Delta_e$. We obtain $\Delta_g = 7.0$--$8.8$~cm$^{-1}$ and $\Delta_e = 15.7$--$17.6$~cm$^{-1}$. Equal values within each pair are required for a single optical site, so the $\sim$2~cm$^{-1}$ spread reflects overlap with neighboring features. The resulting $\Delta_g$ is consistent with the 7.8~cm$^{-1}$ reported for Tm$^{3+}$:LiNbO$_3$~\cite{Sun2012TmLiNbO3}.

The remaining features of the absorption band, including the shoulders near 12560, 12566, and 12606~cm$^{-1}$ are not described by this four-level scheme.  This suggests that additional Tm$^{3+}$ sites contribute to the absorption band. The partial overlap of these shoulder peaks with A--D may contribute to the $\sim$2~cm$^{-1}$ spread in the splittings extracted above. 

Temperature-dependent absorption places a $^3$H$_6$ crystal-field level 7.0--8.8~cm$^{-1}$ above the ground state. In C$_3$ symmetry $^3$H$_6$ has nine crystal field levels, of which eight were previously reported, the lowest at 57~cm$^{-1}$~\cite{Sokolska2000TmLiTaO3}. Those levels were fit to a 9~K emission band with Gaussian profiles tens of cm$^{-1}$ wide which are too broad to resolve a level this close to the ground state.  A similar level at 7.8~cm$^{-1}$ in Tm$^{3+}$:LiNbO$_3$ was likewise found only through temperature-dependent absorption~\cite{Sun2012TmLiNbO3}.

\begin{figure}[t]
\centering
\includegraphics[width=\columnwidth]{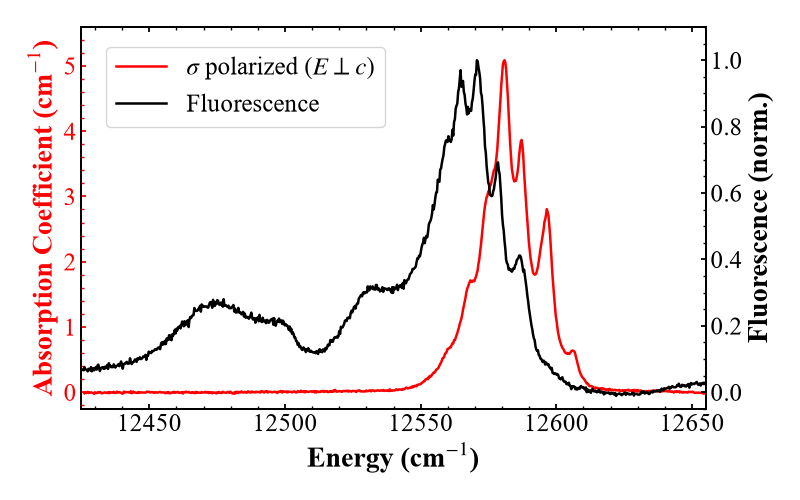}
\caption{$\sigma$-polarized absorption (red, left axis) and normalized fluorescence (black, right axis) of Tm$^{3+}$:LiTaO$_3$ at 3.5~K, with fluorescence excited by a broadband LED centered near 470~nm. The absorption maximum (transition A, $^3$H$_6$(1)$\leftrightarrow{}^3$H$_4$(1a)) coincides with a shoulder of the emission. The emission maximum lies near transition C, $^3$H$_4$(1a)$\rightarrow{}^3$H$_6$(2).}
\label{fig:abs_fluor}
\end{figure}

Fluorescence spectra collected at 3.5~K are compared with the corresponding white-light absorption spectra in Fig.~\ref{fig:abs_fluor}. The fluorescence is primarily attributed to radiative decay from the lowest crystal field level of the $^3$H$_4$ multiplet to the two lowest crystal field levels of the $^3$H$_6$ multiplet.  
The overlapping  peak of the absorption and the shoulder peak of the fluorescence is at roughly 795~nm and is the transition from the lowest $^3$H$_4$ level to the lowest $^3$H$_6$ level. This is the primary transition of interest and is expected to have the longest lifetime and best coherence performance.  Rapid nonradiative decay occurs for higher $^3$H$_4$ multiplet levels.

As we can see the strongest fluorescence peak does not overlap the strongest absorption peak completely, indicating that the $^3$H$_4$(1a) level preferentially radiates to the second crystal field level $^3$H$_6$(2) rather than $^3$H$_6$(1). The relative probability can be estimated through the relative peak heights of the lowest-to-lowest fluorescence peak and the peak of the fluorescence. This ratio is 70.8\%, suggesting that the peak emission probability from $^3$H$_4$(1a) to $^3$H$_6$(2) is 1.41 times stronger than the $^3$H$_4$(1a)$\rightarrow$$^3$H$_6$(1) transition.

The weaker emission near 12475 and 12535~cm$^{-1}$ has no counterpart in the low-temperature absorption and is therefore assigned to transitions from $^3$H$_4$(1a) to excited crystal-field levels of the $^3$H$_6$ ground multiplet. These features lie 105 and 45~cm$^{-1}$ below the $^3$H$_4$(1a) line, in reasonable agreement with the $^3$H$_6$ levels at 115 and 57~cm$^{-1}$ reported in Ref.~\cite{Sokolska2000TmLiTaO3}.

\label{eq:osc}

\begin{figure}[t]
\centering
\includegraphics[width=\columnwidth]{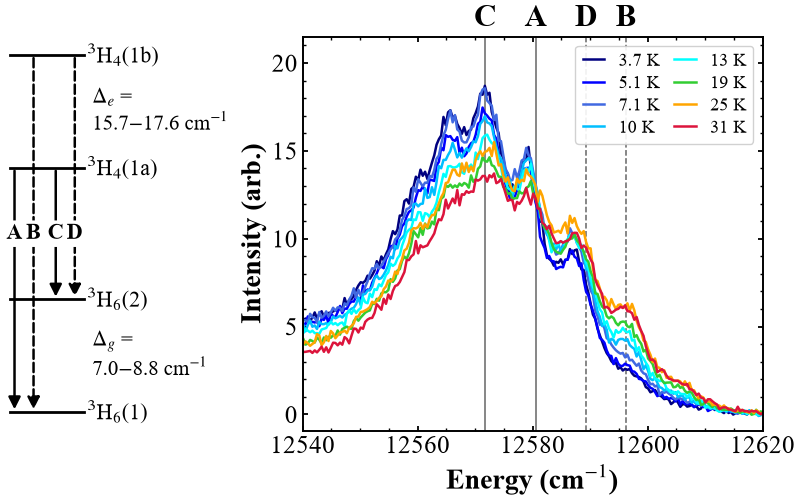}
\caption{Temperature dependent fluorescence from 3.7 to 31~K of Tm$^{3+}$:LiTaO$_3$ . Left: level scheme as in Fig.~2, with emission arrows. Solid arrows and lines mark emission from $^3$H$_4$(1a) (A, C), and dashed arrows and lines mark emission from $^3$H$_4$(1b) (B, D). With increasing temperature, emission at B and D grows relative to A and C as $^3$H$_4$(1b) becomes thermally populated.}
\label{fig:temp_fluor}
\end{figure}

Consistent with thermal redistribution among the lowest crystal field levels, the fluorescence spectrum changes  with temperature. As the temperature is raised, the relative emission intensity on the higher-energy side of the fluorescence band increases, while emission associated primarily with the lowest excited-state component, $^3$H$_4$(1a), decreases (Fig.~\ref{fig:temp_fluor}). This behavior is due to an increase in thermal population of a higher-lying excited-state component, $^3$H$_4$(1b), as temperature is raised, which produces fluorescence at larger transition energies. 

Comparing the assigned A-D transitions that we found from temperature dependent absorption to the temperature dependent fluorescence, we see close agreement.   Transition C,  $^3$H$_4$(1a)$\rightarrow$$^3$H$_6$(2), coincides with the maximum of the fluorescence. Emission at B and D, both originating from $^3$H$_4$(1b), increases with temperature as the 1b component becomes thermally populated. Transition A and C decrease with temperature as the $^3$H$_4$(1a) component loses population. 

The fluorescence peak lower in energy to C, at 12566~cm$^{-1}$, coincides with a peak on the shoulder of the absorption profile we previously attributed to a different site.  Because this shoulder peak increases in absorption with temperature, it likely originates from a thermally populated ground-state level. This line is therefore likely the C transition, $^3$H$_4$(1a)$\rightarrow$$^3$H$_6$(2), of a different site.

\subsection{Persistent Spectral Hole Burning}

\begin{figure}[t]
\centering
\includegraphics[width=\columnwidth]{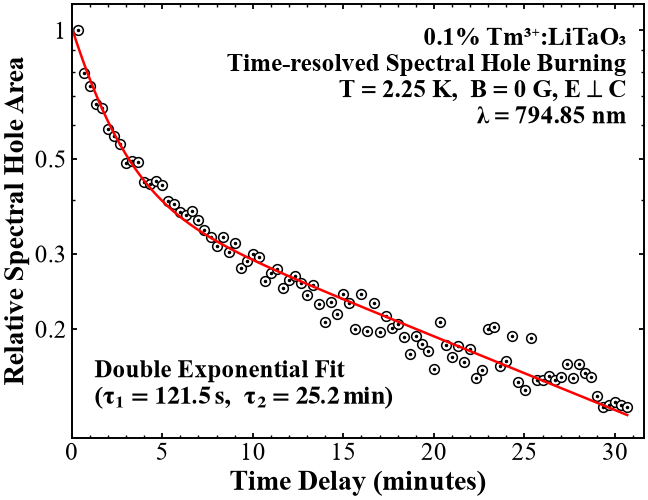}
\caption{Persistent spectral hole decay in 0.1\% Tm$^{3+}$:LiTaO$_3$ at 2.25~K with no applied magnetic field and $E\perp c$. The hole was burned at 794.85~nm. Circles show the hole area versus delay after burning, normalized to its initial value and plotted on a logarithmic scale. The red curve is a double-exponential fit with $\tau_1=121.5$~s and $\tau_2=25.2$~min.}
\label{fig:pshb_decay}
\end{figure}

Tm$^{3+}$:LiTaO$_3$ exhibits long-lived spectral holes at zero applied magnetic field (Fig.~\ref{fig:pshb_decay}). At zero field, spectral holes in other Tm$^{3+}$-doped hosts typically decay on millisecond timescales set by storage in the $^3$F$_4$ metastable level~\cite{Sun2012TmLiNbO3}, and holes lasting minutes or longer have required an applied magnetic field~\cite{Thiel2010,Sinclair2017Waveguide,Sinclair2021,deSeze2006}.

At 2.25~K, the hole decay in Tm$^{3+}$:LiTaO$_3$ is well described by a double-exponential decay with time constants $\tau_1 = 121.5$~s and $\tau_2 = 25.2$~min.  This long-lived zero-field hole burning suggests the involvement of additional shelving states beyond the $^3$F$_4$ metastable level. 

\begin{figure}[t]
\centering
\includegraphics[width=\columnwidth]{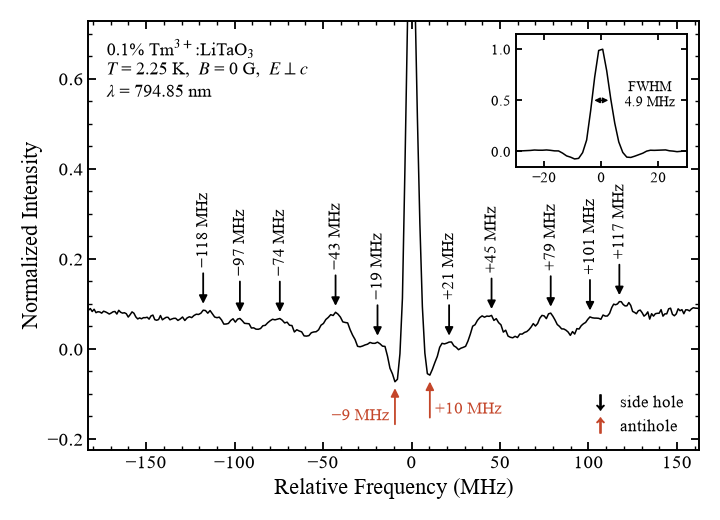}
\caption{Spectral hole burned at 794.85~nm in 0.1\% Tm$^{3+}$:LiTaO$_3$ at 2.25~K with no applied magnetic field and $E\perp c$. Frequency is relative to the burn frequency, and positive signal corresponds to reduced absorption. Black arrows mark five pairs of side holes, and red arrows mark antiholes at $-9$ and $+10$~MHz. The central hole is off scale. Inset: full central hole, with a FWHM of 4.9~MHz.}
\label{fig:sideholes}
\end{figure}

Holes burned at 794.85~nm show additional structure that is symmetric about the central hole (Fig.~\ref{fig:sideholes}). We observe five pairs of side holes at average offsets of $\pm20$, $\pm44$, $\pm77$, $\pm99$, and $\pm118$~MHz ($\pm2$~MHz), together with antiholes at $\pm10$~MHz. The pairs at $\pm44$, $\pm77$, and $\pm118$~MHz are the most prominent and were observed in holes read out from 20~s to 30~min after burning; those at $\pm20$ and $\pm99$~MHz are weaker. The symmetric pattern suggests population redistribution among discrete sublevels.

Because $^{169}$Tm has $I = 1/2$ and no quadrupole moment, it provides no zero-field nuclear hyperfine splittings, so the sublevels responsible most plausibly come from neighboring host nuclei.  The $^7$Li quadrupole splittings in isomorphous LiNbO$_3$ are only tens of kHz~\cite{Thiel2010}, whereas $^{181}$Ta ($I = 7/2$, 100\% abundant) has quadrupole splittings of tens of MHz. We therefore tentatively attribute the shelving states to superhyperfine levels arising from the perturbed quadrupole states of neighboring $^{181}$Ta nuclei. 

For $^{181}$Ta ($I = 7/2$) quadrupole energies produce four doubly degenerate levels, $m = \pm1/2, \pm3/2, \pm5/2$, and $\pm7/2$.  Adjacent splittings form in multiples of $\nu_Q$, where $\nu_Q = e^2qQ/14h$. In bulk LiTaO$_3$ at room temperature $e^2qQ/h = 232$~MHz~\cite{Wortmann1978} giving $\nu_Q =16.6$~MHz and at 77~K $\nu_Q =19.2$ MHz \cite{zhukov1978}. Side holes appear at $\nu_Q$, $2\nu_Q$, $3\nu_Q$, $5\nu_Q$, and $6\nu_Q$, symmetric about the central hole. We see side holes at offsets ($\pm20$, $\pm44$, $\pm77$, $\pm99$, and $\pm118$~MHz) giving $\nu_Q = 19.8 \pm 0.3$~MHz.  The pair at $\pm77$~MHz does not fit this progression, and no distinct feature appears at the predicted $3\nu_Q = 59.5$~MHz. The origin of this deviation is not established. Possible explanations include a second inequivalent Ta neighbor, a second Tm$^{3+}$ site absorbing at 794.85~nm with different Ta splittings, or distortion by an overlapping antihole.

The zero-field side holes are thus broadly consistent with population storage in the superhyperfine levels of neighboring $^{181}$Ta nuclei, but the assignment remains incomplete. The spectral hole pair at $\pm77$~MHz and missing antiholes are not explained. A photoinduced structural or charge-transfer contribution to the hole lifetime cannot be excluded. Optically detected nuclear magnetic resonance and hole burning in magnetic fields will test this assignment directly.

\subsection{Photon Echo}
\begin{figure}[t]
\centering
\includegraphics[width=\columnwidth]{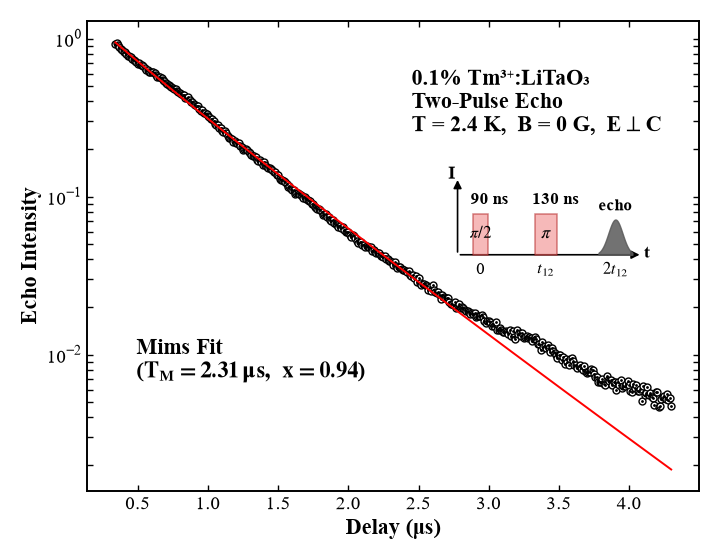}
\caption{Two-pulse photon-echo decay of 0.1\% Tm$^{3+}$:LiTaO$_3$ at 2.4~K with no applied magnetic field and $E\perp c$. Circles show the echo intensity versus pulse separation $t_{12}$. The red curve is a fit to the Mims form $I(t_{12})=I_0\exp[-2(2t_{12}/T_M)^x]$, with $T_M=2.31~\mu$s and $x=0.94$. Inset: pulse sequence, consisting of a 90~ns excitation pulse and a 130~ns rephasing pulse separated by $t_{12}$, with the echo emitted at $2t_{12}$.}
\label{fig:echo_decay}
\end{figure}

Photon-echo measurements were performed on Tm$^{3+}$:LiTaO$_3$ to probe optical decoherence (Fig.~\ref{fig:echo_decay}). At 2.4~K and zero applied magnetic field, the two-pulse echo decay is described by a Mims decay~\cite{Mims1968}  $I(t_{12}) = I_0 \exp[-2(2t_{12}/T_2)^x]$ with $T_2 = 2.31~\mu$s and $x =0.94$, corresponding to a homogeneous linewidth $\Gamma_h = 1/\pi T_2 \approx 138$~kHz. A near-exponential decay ($x \approx 1$) shows no evidence of spectral diffusion on the microsecond timescale, although slower spectral diffusion could be hidden by the process that limits $T_2$.

For $t_{12} > 3~\mu$s, the measured echo intensity increasingly exceeds the fit. This is seen when there is a distribution of optical dephasing rates.  Possibly several Tm$^{3+}$ sites with different coherence lifetimes contribute to the echo, consistent with the overlapping sites that make up the inhomogeneous absorption profile. Ions with longer $T_2$ then dominate the echo at long delays. Alternatively, motional narrowing, in which host nuclear spins undergo flips that begin to partially cancel accumulated dephasing could slow the decay at long delays \cite{Thiel2010}.

\section{Conclusion}

We have reported, to our knowledge, the first  spectral hole burning and optical coherence measurements of the 795~nm $^3$H$_6\rightarrow{}^3$H$_4$ transition in congruent Tm$^{3+}$:LiTaO$_3$. Spectral holes that persist for tens of minutes at zero field make Tm$^{3+}$:LiTaO$_3$ promising for spectral filters and atomic-frequency-comb memories~\cite{Afzelius2009AFC} that require no magnet, an advantage for integration with superconducting circuits.  With its 795~nm transition on the rubidium D1 line, its resistance to photorefractive damage, and the recent availability of wafer-scale thin films~\cite{Wang2024LTOI,Powell2024DCStableModulators}, this identifies LiTaO$_3$ as a promising host for integrated rare-earth ion quantum devices.

Polarized absorption shows the strong $\sigma$ absorption expected for Tm$^{3+}$ on C$_3$ lithium sites. Temperature-dependent absorption of the dominant site gives a ground-state splitting $\Delta_g = 7.0$\textendash$8.8$~cm$^{-1}$ and an excited-state splitting $\Delta_e = 15.7$\textendash$17.6$~cm$^{-1}$. The ground-state value is comparable to the 7.8~cm$^{-1}$ splitting in Tm$^{3+}$:LiNbO$_3$~\cite{Sun2012TmLiNbO3}, and it identifies a $^3$H$_6$ crystal-field level that was not resolved in earlier studies~\cite{Sokolska2000TmLiTaO3}.

At zero applied magnetic field and 2.25~K, spectral holes burned at 794.85~nm decay with time constants of 121.5~s and 25.2~min, roughly five orders of magnitude longer than the millisecond holes produced by $^3$F$_4$ bottleneck storage in other Tm$^{3+}$ hosts. Because $^{169}$Tm ($I=1/2$) has no zero-field hyperfine structure, these holes require a different storage mechanism. We tentatively attribute the persistent holes to population storage in superhyperfine levels arising from neighboring $^{181}$Ta nuclei. Superhyperfine side holes from host nuclei have been observed in Tm$^{3+}$:LiNbO$_3$,
where they arise from $^{6,7}$Li and $^{93}$Nb~\cite{Sinclair2021}, and selective
optical addressing of host nuclear spins through the superhyperfine interaction has
been demonstrated in Er$^{3+}$:Y$_2$SiO$_5$~\cite{Car2018}.  The $\pm 77$~MHz side-hole pair and most of the expected antiholes are not explained by this model. A photoinduced structural or charge-transfer process cannot be excluded.

Two-pulse photon echoes at 2.4~K and zero field give $T_2 = 2.31~\mu$s ($\Gamma_h \approx 138$~kHz). The near-exponential decay ($x = 0.94$) shows no evidence of spectral diffusion on the measurement timescale.

Several future measurements could build on these results. Optically detected nuclear magnetic resonance and spectral hole burning in strong magnetic fields will test the $^{181}$Ta assignment directly.
Site-selective fluorescence and low-temperature absorption, where only $^3$H$_6$(1) is populated, will help in establishing the number and location of Tm$^{3+}$ sites in LiTaO$_3$. Photon echoes measured across the absorption line will establish the usable bandwidth of Tm$^{3+}$:LiTaO$_3$, and two- and three-pulse echoes at millikelvin temperatures and in applied magnetic fields can help identify the mechanisms that limit optical coherence.

\begin{acknowledgments} 
We thank Ralph Hutcheson and Randy Equall for growth of the Tm$^{3+}$:LiTaO$_3$ crystals. This work was supported by the Air Force Research Laboratory under award number FA8750-23-2-0500. The U.S. Government is authorized to reproduce and distribute reprints for government purposes notwithstanding any copyright notation thereon. Any opinions, findings, and conclusions or recommendations expressed in this material are those of the authors and do not necessarily reflect the views of the funder.
\end{acknowledgments}

\section*{DATA AVAILABILITY}
The data that support the findings of this article are not publicly available. The data are available from the authors upon reasonable request.

\section*{CONFLICTS OF INTEREST}
The authors declare no conflicts of interest.

\section*{AI USE DISCLOSURE}
Claude (Anthropic, Opus 5.5), supervised by the authors, was used to
assist with draft revisions of the manuscript text and the formatting
of Figs.~2 and 4.

\bibliography{refs}

\begin{thebibliography}{39}%
\makeatletter
\providecommand \@ifxundefined [1]{%
 \@ifx{#1\undefined}
}%
\providecommand \@ifnum [1]{%
 \ifnum #1\expandafter \@firstoftwo
 \else \expandafter \@secondoftwo
 \fi
}%
\providecommand \@ifx [1]{%
 \ifx #1\expandafter \@firstoftwo
 \else \expandafter \@secondoftwo
 \fi
}%
\providecommand \natexlab [1]{#1}%
\providecommand \enquote  [1]{``#1''}%
\providecommand \bibnamefont  [1]{#1}%
\providecommand \bibfnamefont [1]{#1}%
\providecommand \citenamefont [1]{#1}%
\providecommand \href@noop [0]{\@secondoftwo}%
\providecommand \href [0]{\begingroup \@sanitize@url \@href}%
\providecommand \@href[1]{\@@startlink{#1}\@@href}%
\providecommand \@@href[1]{\endgroup#1\@@endlink}%
\providecommand \@sanitize@url [0]{\catcode `\\12\catcode `\$12\catcode `\&12\catcode `\#12\catcode `\^12\catcode `\_12\catcode `\%12\relax}%
\providecommand \@@startlink[1]{}%
\providecommand \@@endlink[0]{}%
\providecommand \url  [0]{\begingroup\@sanitize@url \@url }%
\providecommand \@url [1]{\endgroup\@href {#1}{\urlprefix }}%
\providecommand \urlprefix  [0]{URL }%
\providecommand \Eprint [0]{\href }%
\providecommand \doibase [0]{https://doi.org/}%
\providecommand \selectlanguage [0]{\@gobble}%
\providecommand \bibinfo  [0]{\@secondoftwo}%
\providecommand \bibfield  [0]{\@secondoftwo}%
\providecommand \translation [1]{[#1]}%
\providecommand \BibitemOpen [0]{}%
\providecommand \bibitemStop [0]{}%
\providecommand \bibitemNoStop [0]{.\EOS\space}%
\providecommand \EOS [0]{\spacefactor3000\relax}%
\providecommand \BibitemShut  [1]{\csname bibitem#1\endcsname}%
\let\auto@bib@innerbib\@empty
\bibitem [{\citenamefont {Zhong}\ \emph {et~al.}(2015)\citenamefont {Zhong}, \citenamefont {Hedges}, \citenamefont {Ahlefeldt}, \citenamefont {Bartholomew}, \citenamefont {Beavan}, \citenamefont {Wittig}, \citenamefont {Longdell},\ and\ \citenamefont {Sellars}}]{Zhong2015}%
  \BibitemOpen
  \bibfield  {author} {\bibinfo {author} {\bibfnamefont {M.}~\bibnamefont {Zhong}}, \bibinfo {author} {\bibfnamefont {M.~P.}\ \bibnamefont {Hedges}}, \bibinfo {author} {\bibfnamefont {R.~L.}\ \bibnamefont {Ahlefeldt}}, \bibinfo {author} {\bibfnamefont {J.~G.}\ \bibnamefont {Bartholomew}}, \bibinfo {author} {\bibfnamefont {S.~E.}\ \bibnamefont {Beavan}}, \bibinfo {author} {\bibfnamefont {S.~M.}\ \bibnamefont {Wittig}}, \bibinfo {author} {\bibfnamefont {J.~J.}\ \bibnamefont {Longdell}},\ and\ \bibinfo {author} {\bibfnamefont {M.~J.}\ \bibnamefont {Sellars}},\ }\bibfield  {title} {\bibinfo {title} {Optically addressable nuclear spins in a solid with a six-hour coherence time},\ }\href {https://doi.org/10.1038/nature14025} {\bibfield  {journal} {\bibinfo  {journal} {Nature}\ }\textbf {\bibinfo {volume} {517}},\ \bibinfo {pages} {177} (\bibinfo {year} {2015})}\BibitemShut {NoStop}%
\bibitem [{\citenamefont {B{\"o}ttger}\ \emph {et~al.}(2006)\citenamefont {B{\"o}ttger}, \citenamefont {Thiel}, \citenamefont {Sun},\ and\ \citenamefont {Cone}}]{Boettger2006SpectralDiffusion}%
  \BibitemOpen
  \bibfield  {author} {\bibinfo {author} {\bibfnamefont {T.}~\bibnamefont {B{\"o}ttger}}, \bibinfo {author} {\bibfnamefont {C.~W.}\ \bibnamefont {Thiel}}, \bibinfo {author} {\bibfnamefont {Y.}~\bibnamefont {Sun}},\ and\ \bibinfo {author} {\bibfnamefont {R.~L.}\ \bibnamefont {Cone}},\ }\bibfield  {title} {\bibinfo {title} {Optical decoherence and spectral diffusion at 1.5~{$\mu$m} in {Er$^{3+}$:Y$_2$SiO$_5$} versus magnetic field, temperature, and {Er$^{3+}$} concentration},\ }\href {https://doi.org/10.1103/PhysRevB.73.075101} {\bibfield  {journal} {\bibinfo  {journal} {Phys. Rev. B}\ }\textbf {\bibinfo {volume} {73}},\ \bibinfo {pages} {075101} (\bibinfo {year} {2006})}\BibitemShut {NoStop}%
\bibitem [{\citenamefont {Thiel}\ \emph {et~al.}(2011)\citenamefont {Thiel}, \citenamefont {B{\"o}ttger},\ and\ \citenamefont {Cone}}]{Thiel2011RareEarth}%
  \BibitemOpen
  \bibfield  {author} {\bibinfo {author} {\bibfnamefont {C.~W.}\ \bibnamefont {Thiel}}, \bibinfo {author} {\bibfnamefont {T.}~\bibnamefont {B{\"o}ttger}},\ and\ \bibinfo {author} {\bibfnamefont {R.~L.}\ \bibnamefont {Cone}},\ }\bibfield  {title} {\bibinfo {title} {Rare-earth-doped materials for applications in quantum information storage and signal processing},\ }\href@noop {} {\bibfield  {journal} {\bibinfo  {journal} {J. Lumin.}\ }\textbf {\bibinfo {volume} {131}},\ \bibinfo {pages} {353} (\bibinfo {year} {2011})}\BibitemShut {NoStop}%
\bibitem [{\citenamefont {Sinclair}\ \emph {et~al.}(2014)\citenamefont {Sinclair}, \citenamefont {Saglamyurek}, \citenamefont {Mallahzadeh}, \citenamefont {Slater}, \citenamefont {George}, \citenamefont {Ricken}, \citenamefont {Hedges}, \citenamefont {Oblak}, \citenamefont {Simon}, \citenamefont {Sohler},\ and\ \citenamefont {Tittel}}]{Sinclair2014SpectralMultiplexing}%
  \BibitemOpen
  \bibfield  {author} {\bibinfo {author} {\bibfnamefont {N.}~\bibnamefont {Sinclair}}, \bibinfo {author} {\bibfnamefont {E.}~\bibnamefont {Saglamyurek}}, \bibinfo {author} {\bibfnamefont {H.}~\bibnamefont {Mallahzadeh}}, \bibinfo {author} {\bibfnamefont {J.~A.}\ \bibnamefont {Slater}}, \bibinfo {author} {\bibfnamefont {M.}~\bibnamefont {George}}, \bibinfo {author} {\bibfnamefont {R.}~\bibnamefont {Ricken}}, \bibinfo {author} {\bibfnamefont {M.~P.}\ \bibnamefont {Hedges}}, \bibinfo {author} {\bibfnamefont {D.}~\bibnamefont {Oblak}}, \bibinfo {author} {\bibfnamefont {C.}~\bibnamefont {Simon}}, \bibinfo {author} {\bibfnamefont {W.}~\bibnamefont {Sohler}},\ and\ \bibinfo {author} {\bibfnamefont {W.}~\bibnamefont {Tittel}},\ }\bibfield  {title} {\bibinfo {title} {Spectral multiplexing for scalable quantum photonics using an atomic frequency comb quantum memory and feed-forward control},\ }\href {https://doi.org/10.1103/PhysRevLett.113.053603} {\bibfield  {journal} {\bibinfo  {journal} {Phys. Rev. Lett.}\ }\textbf
  {\bibinfo {volume} {113}},\ \bibinfo {pages} {053603} (\bibinfo {year} {2014})}\BibitemShut {NoStop}%
\bibitem [{\citenamefont {Thiel}\ \emph {et~al.}(2014{\natexlab{a}})\citenamefont {Thiel}, \citenamefont {Sinclair}, \citenamefont {Tittel},\ and\ \citenamefont {Cone}}]{Thiel2014YGG}%
  \BibitemOpen
  \bibfield  {author} {\bibinfo {author} {\bibfnamefont {C.~W.}\ \bibnamefont {Thiel}}, \bibinfo {author} {\bibfnamefont {N.}~\bibnamefont {Sinclair}}, \bibinfo {author} {\bibfnamefont {W.}~\bibnamefont {Tittel}},\ and\ \bibinfo {author} {\bibfnamefont {R.~L.}\ \bibnamefont {Cone}},\ }\bibfield  {title} {\bibinfo {title} {{Tm$^{3+}$:Y$_3$Ga$_5$O$_{12}$} materials for spectrally multiplexed quantum memories},\ }\href {https://doi.org/10.1103/PhysRevLett.113.160501} {\bibfield  {journal} {\bibinfo  {journal} {Phys. Rev. Lett.}\ }\textbf {\bibinfo {volume} {113}},\ \bibinfo {pages} {160501} (\bibinfo {year} {2014}{\natexlab{a}})}\BibitemShut {NoStop}%
\bibitem [{\citenamefont {Chakraborty}\ \emph {et~al.}(2025)\citenamefont {Chakraborty}, \citenamefont {Das}, \citenamefont {van Brug}, \citenamefont {Pietx-Casas}, \citenamefont {Wang}, \citenamefont {Castro~do Amaral}, \citenamefont {Tchebotareva},\ and\ \citenamefont {Tittel}}]{Chakraborty2025SpectralRepeater}%
  \BibitemOpen
  \bibfield  {author} {\bibinfo {author} {\bibfnamefont {T.}~\bibnamefont {Chakraborty}}, \bibinfo {author} {\bibfnamefont {A.}~\bibnamefont {Das}}, \bibinfo {author} {\bibfnamefont {H.}~\bibnamefont {van Brug}}, \bibinfo {author} {\bibfnamefont {O.}~\bibnamefont {Pietx-Casas}}, \bibinfo {author} {\bibfnamefont {P.~C.}\ \bibnamefont {Wang}}, \bibinfo {author} {\bibfnamefont {G.}~\bibnamefont {Castro~do Amaral}}, \bibinfo {author} {\bibfnamefont {A.~L.}\ \bibnamefont {Tchebotareva}},\ and\ \bibinfo {author} {\bibfnamefont {W.}~\bibnamefont {Tittel}},\ }\bibfield  {title} {\bibinfo {title} {Towards a spectrally multiplexed quantum repeater},\ }\href {https://doi.org/10.1038/s41534-024-00946-2} {\bibfield  {journal} {\bibinfo  {journal} {npj Quantum Inf.}\ }\textbf {\bibinfo {volume} {11}},\ \bibinfo {pages} {3} (\bibinfo {year} {2025})}\BibitemShut {NoStop}%
\bibitem [{\citenamefont {Williamson}\ \emph {et~al.}(2014)\citenamefont {Williamson}, \citenamefont {Chen},\ and\ \citenamefont {Longdell}}]{Williamson2014Transducer}%
  \BibitemOpen
  \bibfield  {author} {\bibinfo {author} {\bibfnamefont {L.~A.}\ \bibnamefont {Williamson}}, \bibinfo {author} {\bibfnamefont {Y.-H.}\ \bibnamefont {Chen}},\ and\ \bibinfo {author} {\bibfnamefont {J.~J.}\ \bibnamefont {Longdell}},\ }\bibfield  {title} {\bibinfo {title} {Magneto-optic modulator with unit quantum efficiency},\ }\href {https://doi.org/10.1103/PhysRevLett.113.203601} {\bibfield  {journal} {\bibinfo  {journal} {Phys. Rev. Lett.}\ }\textbf {\bibinfo {volume} {113}},\ \bibinfo {pages} {203601} (\bibinfo {year} {2014})}\BibitemShut {NoStop}%
\bibitem [{\citenamefont {Babbitt}\ \emph {et~al.}(2007)\citenamefont {Babbitt}, \citenamefont {Neifeld},\ and\ \citenamefont {Merkel}}]{Babbitt2007SSH}%
  \BibitemOpen
  \bibfield  {author} {\bibinfo {author} {\bibfnamefont {W.~R.}\ \bibnamefont {Babbitt}}, \bibinfo {author} {\bibfnamefont {M.~A.}\ \bibnamefont {Neifeld}},\ and\ \bibinfo {author} {\bibfnamefont {K.~D.}\ \bibnamefont {Merkel}},\ }\bibfield  {title} {\bibinfo {title} {Broadband analog to digital conversion with spatial-spectral holography},\ }\href@noop {} {\bibfield  {journal} {\bibinfo  {journal} {J. Lumin.}\ }\textbf {\bibinfo {volume} {127}},\ \bibinfo {pages} {152} (\bibinfo {year} {2007})}\BibitemShut {NoStop}%
\bibitem [{\citenamefont {Sinclair}\ \emph {et~al.}(2017)\citenamefont {Sinclair}, \citenamefont {Oblak}, \citenamefont {Thiel}, \citenamefont {Cone},\ and\ \citenamefont {Tittel}}]{Sinclair2017Waveguide}%
  \BibitemOpen
  \bibfield  {author} {\bibinfo {author} {\bibfnamefont {N.}~\bibnamefont {Sinclair}}, \bibinfo {author} {\bibfnamefont {D.}~\bibnamefont {Oblak}}, \bibinfo {author} {\bibfnamefont {C.~W.}\ \bibnamefont {Thiel}}, \bibinfo {author} {\bibfnamefont {R.~L.}\ \bibnamefont {Cone}},\ and\ \bibinfo {author} {\bibfnamefont {W.}~\bibnamefont {Tittel}},\ }\bibfield  {title} {\bibinfo {title} {Properties of a rare-earth-ion-doped waveguide at sub-kelvin temperatures for quantum signal processing},\ }\href {https://doi.org/10.1103/PhysRevLett.118.100504} {\bibfield  {journal} {\bibinfo  {journal} {Phys. Rev. Lett.}\ }\textbf {\bibinfo {volume} {118}},\ \bibinfo {pages} {100504} (\bibinfo {year} {2017})}\BibitemShut {NoStop}%
\bibitem [{\citenamefont {Thiel}\ \emph {et~al.}(2012)\citenamefont {Thiel}, \citenamefont {Sun}, \citenamefont {Macfarlane}, \citenamefont {B{\"o}ttger},\ and\ \citenamefont {Cone}}]{Thiel2012WaveguideMemories}%
  \BibitemOpen
  \bibfield  {author} {\bibinfo {author} {\bibfnamefont {C.~W.}\ \bibnamefont {Thiel}}, \bibinfo {author} {\bibfnamefont {Y.}~\bibnamefont {Sun}}, \bibinfo {author} {\bibfnamefont {R.~M.}\ \bibnamefont {Macfarlane}}, \bibinfo {author} {\bibfnamefont {T.}~\bibnamefont {B{\"o}ttger}},\ and\ \bibinfo {author} {\bibfnamefont {R.~L.}\ \bibnamefont {Cone}},\ }\bibfield  {title} {\bibinfo {title} {Rare-earth-doped {LiNbO$_3$} and {KTiOPO$_4$} ({KTP}) for waveguide quantum memories},\ }\href@noop {} {\bibfield  {journal} {\bibinfo  {journal} {J. Phys. B: At. Mol. Opt. Phys.}\ }\textbf {\bibinfo {volume} {45}},\ \bibinfo {pages} {124013} (\bibinfo {year} {2012})}\BibitemShut {NoStop}%
\bibitem [{\citenamefont {Saglamyurek}\ \emph {et~al.}(2011)\citenamefont {Saglamyurek}, \citenamefont {Sinclair}, \citenamefont {Jin}, \citenamefont {Slater}, \citenamefont {Oblak}, \citenamefont {Bussi{\`e}res}, \citenamefont {George}, \citenamefont {Ricken}, \citenamefont {Sohler},\ and\ \citenamefont {Tittel}}]{Saglamyurek2011WaveguideMemory}%
  \BibitemOpen
  \bibfield  {author} {\bibinfo {author} {\bibfnamefont {E.}~\bibnamefont {Saglamyurek}}, \bibinfo {author} {\bibfnamefont {N.}~\bibnamefont {Sinclair}}, \bibinfo {author} {\bibfnamefont {J.}~\bibnamefont {Jin}}, \bibinfo {author} {\bibfnamefont {J.~A.}\ \bibnamefont {Slater}}, \bibinfo {author} {\bibfnamefont {D.}~\bibnamefont {Oblak}}, \bibinfo {author} {\bibfnamefont {F.}~\bibnamefont {Bussi{\`e}res}}, \bibinfo {author} {\bibfnamefont {M.}~\bibnamefont {George}}, \bibinfo {author} {\bibfnamefont {R.}~\bibnamefont {Ricken}}, \bibinfo {author} {\bibfnamefont {W.}~\bibnamefont {Sohler}},\ and\ \bibinfo {author} {\bibfnamefont {W.}~\bibnamefont {Tittel}},\ }\bibfield  {title} {\bibinfo {title} {Broadband waveguide quantum memory for entangled photons},\ }\href {https://doi.org/10.1038/nature09719} {\bibfield  {journal} {\bibinfo  {journal} {Nature}\ }\textbf {\bibinfo {volume} {469}},\ \bibinfo {pages} {512} (\bibinfo {year} {2011})}\BibitemShut {NoStop}%
\bibitem [{\citenamefont {Wang}\ \emph {et~al.}(2022)\citenamefont {Wang}, \citenamefont {Yang}, \citenamefont {Shen}, \citenamefont {Fu}, \citenamefont {Xu}, \citenamefont {Cone}, \citenamefont {Thiel},\ and\ \citenamefont {Tang}}]{wangErLiNb2022}%
  \BibitemOpen
  \bibfield  {author} {\bibinfo {author} {\bibfnamefont {S.}~\bibnamefont {Wang}}, \bibinfo {author} {\bibfnamefont {L.}~\bibnamefont {Yang}}, \bibinfo {author} {\bibfnamefont {M.}~\bibnamefont {Shen}}, \bibinfo {author} {\bibfnamefont {W.}~\bibnamefont {Fu}}, \bibinfo {author} {\bibfnamefont {Y.}~\bibnamefont {Xu}}, \bibinfo {author} {\bibfnamefont {R.~L.}\ \bibnamefont {Cone}}, \bibinfo {author} {\bibfnamefont {C.~W.}\ \bibnamefont {Thiel}},\ and\ \bibinfo {author} {\bibfnamefont {H.~X.}\ \bibnamefont {Tang}},\ }\bibfield  {title} {\bibinfo {title} {{Er:LiNbO$_3$} with high optical coherence enabling optical thickness control},\ }\href {https://doi.org/10.1103/PhysRevApplied.18.014069} {\bibfield  {journal} {\bibinfo  {journal} {Phys. Rev. Appl.}\ }\textbf {\bibinfo {volume} {18}},\ \bibinfo {pages} {014069} (\bibinfo {year} {2022})}\BibitemShut {NoStop}%
\bibitem [{\citenamefont {Dutta}\ \emph {et~al.}(2023)\citenamefont {Dutta}, \citenamefont {Zhao}, \citenamefont {Saha}, \citenamefont {Farfurnik}, \citenamefont {Goldschmidt},\ and\ \citenamefont {Waks}}]{Dutta2023AFCMemory}%
  \BibitemOpen
  \bibfield  {author} {\bibinfo {author} {\bibfnamefont {S.}~\bibnamefont {Dutta}}, \bibinfo {author} {\bibfnamefont {Y.}~\bibnamefont {Zhao}}, \bibinfo {author} {\bibfnamefont {U.}~\bibnamefont {Saha}}, \bibinfo {author} {\bibfnamefont {D.}~\bibnamefont {Farfurnik}}, \bibinfo {author} {\bibfnamefont {E.~A.}\ \bibnamefont {Goldschmidt}},\ and\ \bibinfo {author} {\bibfnamefont {E.}~\bibnamefont {Waks}},\ }\bibfield  {title} {\bibinfo {title} {An atomic frequency comb memory in rare-earth-doped thin-film lithium niobate},\ }\href@noop {} {\bibfield  {journal} {\bibinfo  {journal} {ACS Photonics}\ }\textbf {\bibinfo {volume} {10}},\ \bibinfo {pages} {1104} (\bibinfo {year} {2023})}\BibitemShut {NoStop}%
\bibitem [{\citenamefont {Sun}\ \emph {et~al.}(2012)\citenamefont {Sun}, \citenamefont {Thiel},\ and\ \citenamefont {Cone}}]{Sun2012TmLiNbO3}%
  \BibitemOpen
  \bibfield  {author} {\bibinfo {author} {\bibfnamefont {Y.}~\bibnamefont {Sun}}, \bibinfo {author} {\bibfnamefont {C.~W.}\ \bibnamefont {Thiel}},\ and\ \bibinfo {author} {\bibfnamefont {R.~L.}\ \bibnamefont {Cone}},\ }\bibfield  {title} {\bibinfo {title} {Optical decoherence and energy level structure of 0.1\% {Tm$^{3+}$:LiNbO$_3$}},\ }\href {https://doi.org/10.1103/PhysRevB.85.165106} {\bibfield  {journal} {\bibinfo  {journal} {Phys. Rev. B}\ }\textbf {\bibinfo {volume} {85}},\ \bibinfo {pages} {165106} (\bibinfo {year} {2012})}\BibitemShut {NoStop}%
\bibitem [{\citenamefont {Powell}\ \emph {et~al.}(2024)\citenamefont {Powell}, \citenamefont {Li}, \citenamefont {Assumpcao}, \citenamefont {Magalh{\~a}es}, \citenamefont {Sinclair},\ and\ \citenamefont {Lon{\v{c}}ar}}]{Powell2024DCStableModulators}%
  \BibitemOpen
  \bibfield  {author} {\bibinfo {author} {\bibfnamefont {K.}~\bibnamefont {Powell}}, \bibinfo {author} {\bibfnamefont {X.}~\bibnamefont {Li}}, \bibinfo {author} {\bibfnamefont {D.}~\bibnamefont {Assumpcao}}, \bibinfo {author} {\bibfnamefont {L.}~\bibnamefont {Magalh{\~a}es}}, \bibinfo {author} {\bibfnamefont {N.}~\bibnamefont {Sinclair}},\ and\ \bibinfo {author} {\bibfnamefont {M.}~\bibnamefont {Lon{\v{c}}ar}},\ }\bibfield  {title} {\bibinfo {title} {{DC}-stable electro-optic modulators using thin-film lithium tantalate},\ }\href@noop {} {\bibfield  {journal} {\bibinfo  {journal} {Opt. Express}\ }\textbf {\bibinfo {volume} {32}},\ \bibinfo {pages} {44115} (\bibinfo {year} {2024})}\BibitemShut {NoStop}%
\bibitem [{\citenamefont {Maring}\ \emph {et~al.}(2017)\citenamefont {Maring}, \citenamefont {Farrera}, \citenamefont {Kutluer}, \citenamefont {Mazzera}, \citenamefont {Heinze},\ and\ \citenamefont {de~Riedmatten}}]{Maring2017}%
  \BibitemOpen
  \bibfield  {author} {\bibinfo {author} {\bibfnamefont {N.}~\bibnamefont {Maring}}, \bibinfo {author} {\bibfnamefont {P.}~\bibnamefont {Farrera}}, \bibinfo {author} {\bibfnamefont {K.}~\bibnamefont {Kutluer}}, \bibinfo {author} {\bibfnamefont {M.}~\bibnamefont {Mazzera}}, \bibinfo {author} {\bibfnamefont {G.}~\bibnamefont {Heinze}},\ and\ \bibinfo {author} {\bibfnamefont {H.}~\bibnamefont {de~Riedmatten}},\ }\bibfield  {title} {\bibinfo {title} {Photonic quantum state transfer between a cold atomic gas and a crystal},\ }\href {https://doi.org/10.1038/nature24468} {\bibfield  {journal} {\bibinfo  {journal} {Nature}\ }\textbf {\bibinfo {volume} {551}},\ \bibinfo {pages} {485} (\bibinfo {year} {2017})}\BibitemShut {NoStop}%
\bibitem [{\citenamefont {Chai}\ \emph {et~al.}(2026)\citenamefont {Chai}, \citenamefont {Ghoshal}, \citenamefont {Tiwari}, \citenamefont {Kolar}, \citenamefont {Pingault}, \citenamefont {Bernien},\ and\ \citenamefont {Zhong}}]{Chai2026}%
  \BibitemOpen
  \bibfield  {author} {\bibinfo {author} {\bibfnamefont {Y.}~\bibnamefont {Chai}}, \bibinfo {author} {\bibfnamefont {D.}~\bibnamefont {Ghoshal}}, \bibinfo {author} {\bibfnamefont {N.~P.}\ \bibnamefont {Tiwari}}, \bibinfo {author} {\bibfnamefont {A.}~\bibnamefont {Kolar}}, \bibinfo {author} {\bibfnamefont {B.}~\bibnamefont {Pingault}}, \bibinfo {author} {\bibfnamefont {H.}~\bibnamefont {Bernien}},\ and\ \bibinfo {author} {\bibfnamefont {T.}~\bibnamefont {Zhong}},\ }\href {https://doi.org/10.48550/arXiv.2602.02653} {\bibinfo {title} {A hybrid quantum network linking telecom-wavelength atomic and solid-state nodes}} (\bibinfo {year} {2026}),\ \Eprint {https://arxiv.org/abs/2602.02653} {arXiv:2602.02653 [quant-ph]} \BibitemShut {NoStop}%
\bibitem [{\citenamefont {Gu}\ \emph {et~al.}(2025)\citenamefont {Gu}, \citenamefont {Menon}, \citenamefont {Maier}, \citenamefont {Das}, \citenamefont {Chakraborty}, \citenamefont {Tittel}, \citenamefont {Bernien},\ and\ \citenamefont {Borregaard}}]{Gu2025}%
  \BibitemOpen
  \bibfield  {author} {\bibinfo {author} {\bibfnamefont {F.}~\bibnamefont {Gu}}, \bibinfo {author} {\bibfnamefont {S.~G.}\ \bibnamefont {Menon}}, \bibinfo {author} {\bibfnamefont {D.}~\bibnamefont {Maier}}, \bibinfo {author} {\bibfnamefont {A.}~\bibnamefont {Das}}, \bibinfo {author} {\bibfnamefont {T.}~\bibnamefont {Chakraborty}}, \bibinfo {author} {\bibfnamefont {W.}~\bibnamefont {Tittel}}, \bibinfo {author} {\bibfnamefont {H.}~\bibnamefont {Bernien}},\ and\ \bibinfo {author} {\bibfnamefont {J.}~\bibnamefont {Borregaard}},\ }\bibfield  {title} {\bibinfo {title} {Hybrid quantum repeaters with ensemble-based quantum memories and single-spin photon transducers},\ }\href {https://doi.org/10.1038/s41534-025-01119-5} {\bibfield  {journal} {\bibinfo  {journal} {npj Quantum Inf.}\ }\textbf {\bibinfo {volume} {11}},\ \bibinfo {pages} {182} (\bibinfo {year} {2025})}\BibitemShut {NoStop}%
\bibitem [{\citenamefont {Thiel}\ \emph {et~al.}(2014{\natexlab{b}})\citenamefont {Thiel}, \citenamefont {Sinclair}, \citenamefont {Tittel},\ and\ \citenamefont {Cone}}]{Thiel2014YGGDecoherence}%
  \BibitemOpen
  \bibfield  {author} {\bibinfo {author} {\bibfnamefont {C.~W.}\ \bibnamefont {Thiel}}, \bibinfo {author} {\bibfnamefont {N.}~\bibnamefont {Sinclair}}, \bibinfo {author} {\bibfnamefont {W.}~\bibnamefont {Tittel}},\ and\ \bibinfo {author} {\bibfnamefont {R.~L.}\ \bibnamefont {Cone}},\ }\bibfield  {title} {\bibinfo {title} {Optical decoherence studies of {Tm$^{3+}$:Y$_3$Ga$_5$O$_{12}$}},\ }\href {https://doi.org/10.1103/PhysRevB.90.214301} {\bibfield  {journal} {\bibinfo  {journal} {Phys. Rev. B}\ }\textbf {\bibinfo {volume} {90}},\ \bibinfo {pages} {214301} (\bibinfo {year} {2014}{\natexlab{b}})}\BibitemShut {NoStop}%
\bibitem [{\citenamefont {Ferrier}\ \emph {et~al.}(2018)\citenamefont {Ferrier}, \citenamefont {Ilas}, \citenamefont {Goldner},\ and\ \citenamefont {Louchet-Chauvet}}]{Ferrier2018}%
  \BibitemOpen
  \bibfield  {author} {\bibinfo {author} {\bibfnamefont {A.}~\bibnamefont {Ferrier}}, \bibinfo {author} {\bibfnamefont {S.}~\bibnamefont {Ilas}}, \bibinfo {author} {\bibfnamefont {P.}~\bibnamefont {Goldner}},\ and\ \bibinfo {author} {\bibfnamefont {A.}~\bibnamefont {Louchet-Chauvet}},\ }\bibfield  {title} {\bibinfo {title} {Scandium doped {Tm:YAG} ceramics and single crystals: Coherent and high resolution spectroscopy},\ }\href@noop {} {\bibfield  {journal} {\bibinfo  {journal} {J. Lumin.}\ }\textbf {\bibinfo {volume} {194}},\ \bibinfo {pages} {116} (\bibinfo {year} {2018})}\BibitemShut {NoStop}%
\bibitem [{\citenamefont {Zhang}\ \emph {et~al.}(2020)\citenamefont {Zhang}, \citenamefont {Louchet-Chauvet}, \citenamefont {Morvan}, \citenamefont {Berger}, \citenamefont {Goldner},\ and\ \citenamefont {Ferrier}}]{Zhang2020}%
  \BibitemOpen
  \bibfield  {author} {\bibinfo {author} {\bibfnamefont {Z.}~\bibnamefont {Zhang}}, \bibinfo {author} {\bibfnamefont {A.}~\bibnamefont {Louchet-Chauvet}}, \bibinfo {author} {\bibfnamefont {L.}~\bibnamefont {Morvan}}, \bibinfo {author} {\bibfnamefont {P.}~\bibnamefont {Berger}}, \bibinfo {author} {\bibfnamefont {P.}~\bibnamefont {Goldner}},\ and\ \bibinfo {author} {\bibfnamefont {A.}~\bibnamefont {Ferrier}},\ }\bibfield  {title} {\bibinfo {title} {Tailoring the {$^3$F$_4$} level lifetime in {Tm$^{3+}$:Y$_3$Al$_5$O$_{12}$} by {Eu$^{3+}$} co-doping for signal processing application},\ }\href {https://doi.org/10.1016/j.jlumin.2020.117107} {\bibfield  {journal} {\bibinfo  {journal} {J. Lumin.}\ }\textbf {\bibinfo {volume} {222}},\ \bibinfo {pages} {117107} (\bibinfo {year} {2020})}\BibitemShut {NoStop}%
\bibitem [{\citenamefont {Sok{\'o}lska}\ \emph {et~al.}(2000)\citenamefont {Sok{\'o}lska}, \citenamefont {Ryba-Romanowski}, \citenamefont {Go{\l}{\k{a}}b}, \citenamefont {Baba}, \citenamefont {{\'S}wirkowicz},\ and\ \citenamefont {{\L}ukasiewicz}}]{Sokolska2000TmLiTaO3}%
  \BibitemOpen
  \bibfield  {author} {\bibinfo {author} {\bibfnamefont {I.}~\bibnamefont {Sok{\'o}lska}}, \bibinfo {author} {\bibfnamefont {W.}~\bibnamefont {Ryba-Romanowski}}, \bibinfo {author} {\bibfnamefont {S.}~\bibnamefont {Go{\l}{\k{a}}b}}, \bibinfo {author} {\bibfnamefont {M.}~\bibnamefont {Baba}}, \bibinfo {author} {\bibfnamefont {M.}~\bibnamefont {{\'S}wirkowicz}},\ and\ \bibinfo {author} {\bibfnamefont {T.}~\bibnamefont {{\L}ukasiewicz}},\ }\bibfield  {title} {\bibinfo {title} {Spectroscopy of {LiTaO$_3$:Tm$^{3+}$} crystals},\ }\href@noop {} {\bibfield  {journal} {\bibinfo  {journal} {J. Phys. Chem. Solids}\ }\textbf {\bibinfo {volume} {61}},\ \bibinfo {pages} {1573} (\bibinfo {year} {2000})}\BibitemShut {NoStop}%
\bibitem [{\citenamefont {Sok{\'o}lska}\ \emph {et~al.}(1998)\citenamefont {Sok{\'o}lska}, \citenamefont {Ryba-Romanowski}, \citenamefont {Go{\l}{\k{a}}b}, \citenamefont {Baba},\ and\ \citenamefont {{\L}ukasiewicz}}]{Sokolska1998LaserAssessment}%
  \BibitemOpen
  \bibfield  {author} {\bibinfo {author} {\bibfnamefont {I.}~\bibnamefont {Sok{\'o}lska}}, \bibinfo {author} {\bibfnamefont {W.}~\bibnamefont {Ryba-Romanowski}}, \bibinfo {author} {\bibfnamefont {S.}~\bibnamefont {Go{\l}{\k{a}}b}}, \bibinfo {author} {\bibfnamefont {M.}~\bibnamefont {Baba}},\ and\ \bibinfo {author} {\bibfnamefont {T.}~\bibnamefont {{\L}ukasiewicz}},\ }\bibfield  {title} {\bibinfo {title} {Spectroscopic assessment of {LiTaO$_3$:Tm$^{3+}$} as a potential diode-pumped laser near 1.9~{$\mu$m}},\ }\href@noop {} {\bibfield  {journal} {\bibinfo  {journal} {J. Appl. Phys.}\ }\textbf {\bibinfo {volume} {84}},\ \bibinfo {pages} {5348} (\bibinfo {year} {1998})}\BibitemShut {NoStop}%
\bibitem [{\citenamefont {Zhang}\ \emph {et~al.}(2014)\citenamefont {Zhang}, \citenamefont {Yin}, \citenamefont {Zhang}, \citenamefont {Zhang}, \citenamefont {Zhang}, \citenamefont {Liu}, \citenamefont {Xu},\ and\ \citenamefont {Hang}}]{Zhang2014TmMgLiTaO3}%
  \BibitemOpen
  \bibfield  {author} {\bibinfo {author} {\bibfnamefont {P.}~\bibnamefont {Zhang}}, \bibinfo {author} {\bibfnamefont {J.}~\bibnamefont {Yin}}, \bibinfo {author} {\bibfnamefont {S.}~\bibnamefont {Zhang}}, \bibinfo {author} {\bibfnamefont {R.}~\bibnamefont {Zhang}}, \bibinfo {author} {\bibfnamefont {L.}~\bibnamefont {Zhang}}, \bibinfo {author} {\bibfnamefont {Y.}~\bibnamefont {Liu}}, \bibinfo {author} {\bibfnamefont {J.}~\bibnamefont {Xu}},\ and\ \bibinfo {author} {\bibfnamefont {Y.}~\bibnamefont {Hang}},\ }\bibfield  {title} {\bibinfo {title} {Crystal growth, spectroscopic characterization, and laser operation of {Tm/Mg:LiTaO$_3$} crystal},\ }\href@noop {} {\bibfield  {journal} {\bibinfo  {journal} {Opt. Mater. Express}\ }\textbf {\bibinfo {volume} {4}},\ \bibinfo {pages} {255} (\bibinfo {year} {2014})}\BibitemShut {NoStop}%
\bibitem [{\citenamefont {Gong}\ \emph {et~al.}(2012)\citenamefont {Gong}, \citenamefont {Zhao}, \citenamefont {Yin}, \citenamefont {Hu}, \citenamefont {He},\ and\ \citenamefont {Hang}}]{Gong2012TmMgLiTaO3}%
  \BibitemOpen
  \bibfield  {author} {\bibinfo {author} {\bibfnamefont {J.}~\bibnamefont {Gong}}, \bibinfo {author} {\bibfnamefont {C.~C.}\ \bibnamefont {Zhao}}, \bibinfo {author} {\bibfnamefont {J.~G.}\ \bibnamefont {Yin}}, \bibinfo {author} {\bibfnamefont {P.~C.}\ \bibnamefont {Hu}}, \bibinfo {author} {\bibfnamefont {X.~M.}\ \bibnamefont {He}},\ and\ \bibinfo {author} {\bibfnamefont {Y.}~\bibnamefont {Hang}},\ }\bibfield  {title} {\bibinfo {title} {Optical properties of {Tm,Mg:LiTaO$_3$} laser crystal},\ }\href@noop {} {\bibfield  {journal} {\bibinfo  {journal} {Laser Phys.}\ }\textbf {\bibinfo {volume} {22}},\ \bibinfo {pages} {455} (\bibinfo {year} {2012})}\BibitemShut {NoStop}%
\bibitem [{\citenamefont {Thiel}\ \emph {et~al.}(2010)\citenamefont {Thiel}, \citenamefont {Sun}, \citenamefont {B{\"o}ttger}, \citenamefont {Babbitt},\ and\ \citenamefont {Cone}}]{Thiel2010}%
  \BibitemOpen
  \bibfield  {author} {\bibinfo {author} {\bibfnamefont {C.~W.}\ \bibnamefont {Thiel}}, \bibinfo {author} {\bibfnamefont {Y.}~\bibnamefont {Sun}}, \bibinfo {author} {\bibfnamefont {T.}~\bibnamefont {B{\"o}ttger}}, \bibinfo {author} {\bibfnamefont {W.~R.}\ \bibnamefont {Babbitt}},\ and\ \bibinfo {author} {\bibfnamefont {R.~L.}\ \bibnamefont {Cone}},\ }\bibfield  {title} {\bibinfo {title} {Optical decoherence and persistent spectral hole burning in {Tm$^{3+}$:LiNbO$_3$}},\ }\href {https://doi.org/10.1016/j.jlumin.2009.12.019} {\bibfield  {journal} {\bibinfo  {journal} {J. Lumin.}\ }\textbf {\bibinfo {volume} {130}},\ \bibinfo {pages} {1598} (\bibinfo {year} {2010})}\BibitemShut {NoStop}%
\bibitem [{\citenamefont {Lauritzen}\ \emph {et~al.}(2012)\citenamefont {Lauritzen}, \citenamefont {Timoney}, \citenamefont {Gisin}, \citenamefont {Afzelius}, \citenamefont {de~Riedmatten}, \citenamefont {Sun}, \citenamefont {Macfarlane},\ and\ \citenamefont {Cone}}]{Lauritzen2012EuHyperfine}%
  \BibitemOpen
  \bibfield  {author} {\bibinfo {author} {\bibfnamefont {B.}~\bibnamefont {Lauritzen}}, \bibinfo {author} {\bibfnamefont {N.}~\bibnamefont {Timoney}}, \bibinfo {author} {\bibfnamefont {N.}~\bibnamefont {Gisin}}, \bibinfo {author} {\bibfnamefont {M.}~\bibnamefont {Afzelius}}, \bibinfo {author} {\bibfnamefont {H.}~\bibnamefont {de~Riedmatten}}, \bibinfo {author} {\bibfnamefont {Y.}~\bibnamefont {Sun}}, \bibinfo {author} {\bibfnamefont {R.~M.}\ \bibnamefont {Macfarlane}},\ and\ \bibinfo {author} {\bibfnamefont {R.~L.}\ \bibnamefont {Cone}},\ }\bibfield  {title} {\bibinfo {title} {Spectroscopic investigations of {Eu$^{3+}$:Y$_2$SiO$_5$} for quantum memory applications},\ }\href {https://doi.org/10.1103/PhysRevB.85.115111} {\bibfield  {journal} {\bibinfo  {journal} {Phys. Rev. B}\ }\textbf {\bibinfo {volume} {85}},\ \bibinfo {pages} {115111} (\bibinfo {year} {2012})}\BibitemShut {NoStop}%
\bibitem [{\citenamefont {Nilsson}\ \emph {et~al.}(2004)\citenamefont {Nilsson}, \citenamefont {Rippe}, \citenamefont {Kr{\"o}ll}, \citenamefont {Klieber},\ and\ \citenamefont {Suter}}]{Nilsson2004PrHyperfine}%
  \BibitemOpen
  \bibfield  {author} {\bibinfo {author} {\bibfnamefont {M.}~\bibnamefont {Nilsson}}, \bibinfo {author} {\bibfnamefont {L.}~\bibnamefont {Rippe}}, \bibinfo {author} {\bibfnamefont {S.}~\bibnamefont {Kr{\"o}ll}}, \bibinfo {author} {\bibfnamefont {R.}~\bibnamefont {Klieber}},\ and\ \bibinfo {author} {\bibfnamefont {D.}~\bibnamefont {Suter}},\ }\bibfield  {title} {\bibinfo {title} {Hole-burning techniques for isolation and study of individual hyperfine transitions in inhomogeneously broadened solids demonstrated in {Pr$^{3+}$:Y$_2$SiO$_5$}},\ }\href {https://doi.org/10.1103/PhysRevB.70.214116} {\bibfield  {journal} {\bibinfo  {journal} {Phys. Rev. B}\ }\textbf {\bibinfo {volume} {70}},\ \bibinfo {pages} {214116} (\bibinfo {year} {2004})}\BibitemShut {NoStop}%
\bibitem [{\citenamefont {Ortu}\ \emph {et~al.}(2018)\citenamefont {Ortu}, \citenamefont {Tiranov}, \citenamefont {Welinski}, \citenamefont {Fr{\"o}wis}, \citenamefont {Gisin}, \citenamefont {Ferrier}, \citenamefont {Goldner},\ and\ \citenamefont {Afzelius}}]{Ortu2018}%
  \BibitemOpen
  \bibfield  {author} {\bibinfo {author} {\bibfnamefont {A.}~\bibnamefont {Ortu}}, \bibinfo {author} {\bibfnamefont {A.}~\bibnamefont {Tiranov}}, \bibinfo {author} {\bibfnamefont {S.}~\bibnamefont {Welinski}}, \bibinfo {author} {\bibfnamefont {F.}~\bibnamefont {Fr{\"o}wis}}, \bibinfo {author} {\bibfnamefont {N.}~\bibnamefont {Gisin}}, \bibinfo {author} {\bibfnamefont {A.}~\bibnamefont {Ferrier}}, \bibinfo {author} {\bibfnamefont {P.}~\bibnamefont {Goldner}},\ and\ \bibinfo {author} {\bibfnamefont {M.}~\bibnamefont {Afzelius}},\ }\bibfield  {title} {\bibinfo {title} {Simultaneous coherence enhancement of optical and microwave transitions in solid-state electronic spins},\ }\href {https://doi.org/10.1038/s41563-018-0138-x} {\bibfield  {journal} {\bibinfo  {journal} {Nat. Mater.}\ }\textbf {\bibinfo {volume} {17}},\ \bibinfo {pages} {671} (\bibinfo {year} {2018})}\BibitemShut {NoStop}%
\bibitem [{\citenamefont {Kindem}\ \emph {et~al.}(2018)\citenamefont {Kindem}, \citenamefont {Bartholomew}, \citenamefont {Woodburn}, \citenamefont {Zhong}, \citenamefont {Craiciu}, \citenamefont {Cone}, \citenamefont {Thiel},\ and\ \citenamefont {Faraon}}]{Kindem2018}%
  \BibitemOpen
  \bibfield  {author} {\bibinfo {author} {\bibfnamefont {J.~M.}\ \bibnamefont {Kindem}}, \bibinfo {author} {\bibfnamefont {J.~G.}\ \bibnamefont {Bartholomew}}, \bibinfo {author} {\bibfnamefont {P.~J.~T.}\ \bibnamefont {Woodburn}}, \bibinfo {author} {\bibfnamefont {T.}~\bibnamefont {Zhong}}, \bibinfo {author} {\bibfnamefont {I.}~\bibnamefont {Craiciu}}, \bibinfo {author} {\bibfnamefont {R.~L.}\ \bibnamefont {Cone}}, \bibinfo {author} {\bibfnamefont {C.~W.}\ \bibnamefont {Thiel}},\ and\ \bibinfo {author} {\bibfnamefont {A.}~\bibnamefont {Faraon}},\ }\bibfield  {title} {\bibinfo {title} {Characterization of {$^{171}$Yb$^{3+}$:YVO$_4$} for photonic quantum technologies},\ }\href {https://doi.org/10.1103/PhysRevB.98.024404} {\bibfield  {journal} {\bibinfo  {journal} {Phys. Rev. B}\ }\textbf {\bibinfo {volume} {98}},\ \bibinfo {pages} {024404} (\bibinfo {year} {2018})}\BibitemShut {NoStop}%
\bibitem [{\citenamefont {Chen}\ \emph {et~al.}(2016)\citenamefont {Chen}, \citenamefont {Fernandez-Gonzalvo},\ and\ \citenamefont {Longdell}}]{Chen2016}%
  \BibitemOpen
  \bibfield  {author} {\bibinfo {author} {\bibfnamefont {Y.-H.}\ \bibnamefont {Chen}}, \bibinfo {author} {\bibfnamefont {X.}~\bibnamefont {Fernandez-Gonzalvo}},\ and\ \bibinfo {author} {\bibfnamefont {J.~J.}\ \bibnamefont {Longdell}},\ }\bibfield  {title} {\bibinfo {title} {Coupling erbium spins to a three-dimensional superconducting cavity at zero magnetic field},\ }\href {https://doi.org/10.1103/PhysRevB.94.075117} {\bibfield  {journal} {\bibinfo  {journal} {Phys. Rev. B}\ }\textbf {\bibinfo {volume} {94}},\ \bibinfo {pages} {075117} (\bibinfo {year} {2016})}\BibitemShut {NoStop}%
\bibitem [{\citenamefont {Sinclair}\ \emph {et~al.}(2021)\citenamefont {Sinclair}, \citenamefont {Oblak}, \citenamefont {Saglamyurek}, \citenamefont {Cone}, \citenamefont {Thiel},\ and\ \citenamefont {Tittel}}]{Sinclair2021}%
  \BibitemOpen
  \bibfield  {author} {\bibinfo {author} {\bibfnamefont {N.}~\bibnamefont {Sinclair}}, \bibinfo {author} {\bibfnamefont {D.}~\bibnamefont {Oblak}}, \bibinfo {author} {\bibfnamefont {E.}~\bibnamefont {Saglamyurek}}, \bibinfo {author} {\bibfnamefont {R.~L.}\ \bibnamefont {Cone}}, \bibinfo {author} {\bibfnamefont {C.~W.}\ \bibnamefont {Thiel}},\ and\ \bibinfo {author} {\bibfnamefont {W.}~\bibnamefont {Tittel}},\ }\bibfield  {title} {\bibinfo {title} {Optical coherence and energy-level properties of a {Tm$^{3+}$}-doped {LiNbO$_3$} waveguide at subkelvin temperatures},\ }\href {https://doi.org/10.1103/PhysRevB.103.134105} {\bibfield  {journal} {\bibinfo  {journal} {Phys. Rev. B}\ }\textbf {\bibinfo {volume} {103}},\ \bibinfo {pages} {134105} (\bibinfo {year} {2021})}\BibitemShut {NoStop}%
\bibitem [{\citenamefont {de~Seze}\ \emph {et~al.}(2006)\citenamefont {de~Seze}, \citenamefont {Louchet}, \citenamefont {Crozatier}, \citenamefont {Lorger{\'e}}, \citenamefont {Bretenaker}, \citenamefont {Le~Gou{\"e}t}, \citenamefont {Guillot-No{\"e}l},\ and\ \citenamefont {Goldner}}]{deSeze2006}%
  \BibitemOpen
  \bibfield  {author} {\bibinfo {author} {\bibfnamefont {F.}~\bibnamefont {de~Seze}}, \bibinfo {author} {\bibfnamefont {A.}~\bibnamefont {Louchet}}, \bibinfo {author} {\bibfnamefont {V.}~\bibnamefont {Crozatier}}, \bibinfo {author} {\bibfnamefont {I.}~\bibnamefont {Lorger{\'e}}}, \bibinfo {author} {\bibfnamefont {F.}~\bibnamefont {Bretenaker}}, \bibinfo {author} {\bibfnamefont {J.-L.}\ \bibnamefont {Le~Gou{\"e}t}}, \bibinfo {author} {\bibfnamefont {O.}~\bibnamefont {Guillot-No{\"e}l}},\ and\ \bibinfo {author} {\bibfnamefont {P.}~\bibnamefont {Goldner}},\ }\bibfield  {title} {\bibinfo {title} {Experimental tailoring of a three-level {$\Lambda$} system in {Tm$^{3+}$:YAG}},\ }\href {https://doi.org/10.1103/PhysRevB.73.085112} {\bibfield  {journal} {\bibinfo  {journal} {Phys. Rev. B}\ }\textbf {\bibinfo {volume} {73}},\ \bibinfo {pages} {085112} (\bibinfo {year} {2006})}\BibitemShut {NoStop}%
\bibitem [{\citenamefont {Wortmann}\ \emph {et~al.}(1978)\citenamefont {Wortmann}, \citenamefont {Trollmann}, \citenamefont {Heidemann},\ and\ \citenamefont {Kalvius}}]{Wortmann1978}%
  \BibitemOpen
  \bibfield  {author} {\bibinfo {author} {\bibfnamefont {G.}~\bibnamefont {Wortmann}}, \bibinfo {author} {\bibfnamefont {G.}~\bibnamefont {Trollmann}}, \bibinfo {author} {\bibfnamefont {A.}~\bibnamefont {Heidemann}},\ and\ \bibinfo {author} {\bibfnamefont {G.~M.}\ \bibnamefont {Kalvius}},\ }\bibfield  {title} {\bibinfo {title} {New determination of the electric field gradients and isomer shifts of {$^{181}$Ta} in {NaTaO$_3$} and {LiTaO$_3$}},\ }\href@noop {} {\bibfield  {journal} {\bibinfo  {journal} {Hyperfine Interact.}\ }\textbf {\bibinfo {volume} {4}},\ \bibinfo {pages} {610} (\bibinfo {year} {1978})}\BibitemShut {NoStop}%
\bibitem [{\citenamefont {Zhukov}\ \emph {et~al.}(1978)\citenamefont {Zhukov}, \citenamefont {Soboleva}, \citenamefont {Belyaev},\ and\ \citenamefont {Volkov}}]{zhukov1978}%
  \BibitemOpen
  \bibfield  {author} {\bibinfo {author} {\bibfnamefont {A.~P.}\ \bibnamefont {Zhukov}}, \bibinfo {author} {\bibfnamefont {L.~V.}\ \bibnamefont {Soboleva}}, \bibinfo {author} {\bibfnamefont {L.~M.}\ \bibnamefont {Belyaev}},\ and\ \bibinfo {author} {\bibfnamefont {A.~F.}\ \bibnamefont {Volkov}},\ }\bibfield  {title} {\bibinfo {title} {Niobium-93, lanthanum-139, and tantalum-181 pure {{NQR}} in rare earth orthoniobates and lithium tantalate},\ }\href {https://doi.org/10.1080/00150197808237342} {\bibfield  {journal} {\bibinfo  {journal} {Ferroelectrics}\ }\textbf {\bibinfo {volume} {21}},\ \bibinfo {pages} {601} (\bibinfo {year} {1978})}\BibitemShut {NoStop}%
\bibitem [{\citenamefont {Mims}(1968)}]{Mims1968}%
  \BibitemOpen
  \bibfield  {author} {\bibinfo {author} {\bibfnamefont {W.~B.}\ \bibnamefont {Mims}},\ }\bibfield  {title} {\bibinfo {title} {Phase memory in electron spin echoes, lattice relaxation effects in {CaWO$_4$}: {Er}, {Ce}, {Mn}},\ }\href {https://doi.org/10.1103/PhysRev.168.370} {\bibfield  {journal} {\bibinfo  {journal} {Phys. Rev.}\ }\textbf {\bibinfo {volume} {168}},\ \bibinfo {pages} {370} (\bibinfo {year} {1968})}\BibitemShut {NoStop}%
\bibitem [{\citenamefont {Afzelius}\ \emph {et~al.}(2009)\citenamefont {Afzelius}, \citenamefont {Simon}, \citenamefont {de~Riedmatten},\ and\ \citenamefont {Gisin}}]{Afzelius2009AFC}%
  \BibitemOpen
  \bibfield  {author} {\bibinfo {author} {\bibfnamefont {M.}~\bibnamefont {Afzelius}}, \bibinfo {author} {\bibfnamefont {C.}~\bibnamefont {Simon}}, \bibinfo {author} {\bibfnamefont {H.}~\bibnamefont {de~Riedmatten}},\ and\ \bibinfo {author} {\bibfnamefont {N.}~\bibnamefont {Gisin}},\ }\bibfield  {title} {\bibinfo {title} {Multimode quantum memory based on atomic frequency combs},\ }\href {https://doi.org/10.1103/PhysRevA.79.052329} {\bibfield  {journal} {\bibinfo  {journal} {Phys. Rev. A}\ }\textbf {\bibinfo {volume} {79}},\ \bibinfo {pages} {052329} (\bibinfo {year} {2009})}\BibitemShut {NoStop}%
\bibitem [{\citenamefont {Wang}\ \emph {et~al.}(2024)\citenamefont {Wang}, \citenamefont {Li}, \citenamefont {Riemensberger}, \citenamefont {Lihachev}, \citenamefont {Churaev}, \citenamefont {Kao}, \citenamefont {Ji}, \citenamefont {Zhang}, \citenamefont {Blesin}, \citenamefont {Davydova}, \citenamefont {Chen}, \citenamefont {Huang}, \citenamefont {Wang}, \citenamefont {Ou},\ and\ \citenamefont {Kippenberg}}]{Wang2024LTOI}%
  \BibitemOpen
  \bibfield  {author} {\bibinfo {author} {\bibfnamefont {C.}~\bibnamefont {Wang}}, \bibinfo {author} {\bibfnamefont {Z.}~\bibnamefont {Li}}, \bibinfo {author} {\bibfnamefont {J.}~\bibnamefont {Riemensberger}}, \bibinfo {author} {\bibfnamefont {G.}~\bibnamefont {Lihachev}}, \bibinfo {author} {\bibfnamefont {M.}~\bibnamefont {Churaev}}, \bibinfo {author} {\bibfnamefont {W.}~\bibnamefont {Kao}}, \bibinfo {author} {\bibfnamefont {X.}~\bibnamefont {Ji}}, \bibinfo {author} {\bibfnamefont {J.}~\bibnamefont {Zhang}}, \bibinfo {author} {\bibfnamefont {T.}~\bibnamefont {Blesin}}, \bibinfo {author} {\bibfnamefont {A.}~\bibnamefont {Davydova}}, \bibinfo {author} {\bibfnamefont {Y.}~\bibnamefont {Chen}}, \bibinfo {author} {\bibfnamefont {K.}~\bibnamefont {Huang}}, \bibinfo {author} {\bibfnamefont {X.}~\bibnamefont {Wang}}, \bibinfo {author} {\bibfnamefont {X.}~\bibnamefont {Ou}},\ and\ \bibinfo {author} {\bibfnamefont {T.~J.}\ \bibnamefont {Kippenberg}},\ }\bibfield  {title} {\bibinfo {title} {Lithium tantalate photonic
  integrated circuits for volume manufacturing},\ }\href {https://doi.org/10.1038/s41586-024-07369-1} {\bibfield  {journal} {\bibinfo  {journal} {Nature}\ }\textbf {\bibinfo {volume} {629}},\ \bibinfo {pages} {784} (\bibinfo {year} {2024})}\BibitemShut {NoStop}%
\bibitem [{\citenamefont {Car}\ \emph {et~al.}(2018)\citenamefont {Car}, \citenamefont {Veissier}, \citenamefont {Louchet-Chauvet}, \citenamefont {Le~Gou{\"e}t},\ and\ \citenamefont {Chaneli{\`e}re}}]{Car2018}%
  \BibitemOpen
  \bibfield  {author} {\bibinfo {author} {\bibfnamefont {B.}~\bibnamefont {Car}}, \bibinfo {author} {\bibfnamefont {L.}~\bibnamefont {Veissier}}, \bibinfo {author} {\bibfnamefont {A.}~\bibnamefont {Louchet-Chauvet}}, \bibinfo {author} {\bibfnamefont {J.-L.}\ \bibnamefont {Le~Gou{\"e}t}},\ and\ \bibinfo {author} {\bibfnamefont {T.}~\bibnamefont {Chaneli{\`e}re}},\ }\bibfield  {title} {\bibinfo {title} {Selective optical addressing of nuclear spins through superhyperfine interaction in rare-earth doped solids},\ }\href {https://doi.org/10.1103/PhysRevLett.120.197401} {\bibfield  {journal} {\bibinfo  {journal} {Phys. Rev. Lett.}\ }\textbf {\bibinfo {volume} {120}},\ \bibinfo {pages} {197401} (\bibinfo {year} {2018})}\BibitemShut {NoStop}%
\end{thebibliography}%

\end{document}